\documentclass[11pt]{article}
\usepackage{graphicx,multicol}
\usepackage[numbers,sort&compress]{natbib}

\usepackage{enumitem} %
\usepackage[bottom]{footmisc} %
\usepackage[colorlinks=true, allcolors=black]{hyperref}
\usepackage{xurl}
\usepackage[letterpaper,margin=1.05in]{geometry} %
\title{What Science Owes Itself}

\author{
	Rodrigo~C\'ordova~Rosado$^{1}$\thanks{Email: \href{mailto:rodrigo.cordova_rosado@cfa.harvard.edu}{rodrigo.cordova\_rosado@cfa.harvard.edu}}\\
	\small$^{1}$Center for Astrophysics $|$ Harvard \& Smithsonian, Cambridge, MA, USA
}
\date{\today}

\begin{document}

\maketitle

Science confronts a moment where its foundations are being challenged like never before. For the first time, we are confronting new empirical findings not authored by people, but rather by probabilistic language models -- bringing about advances that are akin to spells \citep{jumper_highly_2021, hassabis_accelerating_2024, schwartz_vibe_2026}. %
I share a perspective from the experience of astrophysics, a data-inundated field which is learning and debating the ways modern Large Language Model (LLM)\footnote{ I avoid the use of the term ``Artificial Intelligence'' given its imprecision to describe the current set of coding and ``reasoning'' models, as well as its science fiction-like connotation and potential conflations with claims of cognition or consciousness.} and machine-learning algorithms are redefining how our work is done \citep{hogg_why_2026, hogg_find_2026}. We must recognize we are debating, along with colleagues across fields \citep{tao_mathematics_2026}, what is the role of humans in the pursuit of empirical knowledge. And yet, this is precisely the debate we have too often ignored: \textit{why} do we seek to ask questions about our world, what is the purpose of the extraordinary lengths we traverse to guess at the rules underpinning existence.

The scientific method, be it described by Bacon, Hume, Popper, Kuhn, or Feyerabend\footnote{See also \citet{baerdemaeker_philosophy_2025} and \citet{cartwright_tangle_2023} for more recent reviews, interventions, and critiques.}, has produced miracles and nightmares. Engendering nuclear fission and cold wars, fertilizer and mustard gas, vaccines and bio-weapons, the advancement of technological and scientific capacity has always invited its excesses. Simultaneously, it has been stained by epochs where the language of science was used to debase and dehumanize, support the erasure of peoples thought inferior -- both physically \citep{mayor_nessus_1995, fenn_biological_2000, hayes_cooperation_2004} and through scholarly works \citep{morton_crania_1839, fabian_skull_2020} -- and uphold the fallacy that humanity can sever itself from the symphony of relations that make life possible \citep{deloria_god_2003, porter_our_2026}. As in all things, humanity's discernment in the use of scientific tools, from pro-social aims to the dooming of our biosphere will leave a legacy,  and it will be left to our descendants to decide whether we truly acted in peoples’ service.

As now multitudes of researchers have encountered, LLMs are astonishing tools \citep{schwartz_vibe_2026, glickman_will_2026, castelvecchi_ai_2026, kakaes_why_2026}. They cleverly sample and replicate humans' past efforts, and in so doing have produced virtuoso-quality analysis scripts and developed novel mathematical proofs \citep{openai_planar_2026}. We have planned observatory schedules and built hundreds of systematic uncertainty tests for our measurements that would have ordinarily taken months, in the span of days. LLMs seem capable of leading code development for industry titans and analyses of Mars rover data \citep{anthropic_claude_2026}... but \textit{should} they? As many have warned \citep{trotta_indiscriminate_2025, ting_artificial_2025, narayanan_why_2025, karamanis_machines_2026, williams_ai_2026, cottom_opinion_2026}, the specter of LLM abuse is haunting article preprint servers \citep{kusumegi_scientific_2025}, journal editorial committees \citep{ansari_compound_2026, sokol_last_2026}, job applications \citep{bommasani2026algorithmic}, classrooms \citep{bastani_generative_2025, fan_beware_2025, stromberg_generative_2026, vance_chicago_2026, stubbs_lessons_2026}, codebases \citep{afroz_ai_2026, liu_debt_2026, boysel_navigating_2026, stenberg_end_2026}, and policy discussions.\footnote{The political, economic, and labor implications of LLM proliferation are vast and complex, incurring responses from heads of state as well as local communities \citep{kim_ai_2026, gramlich_how_2026}. Concerns over privacy, security, and dignity rightfully abound, and show no signs of abating \citep{amodei_adolescence_2026, amnestyinternational_unlawful_2026, farge_ai_2026}.} Moreover, the credibility of science has rarely been in such a deep crisis of trust from the public \citep{cologna_trust_2025, kearney_kff_2026, jamison_mmr_2026}. The erosion of public trust could likely worsen as scientists further offload cognitive tasks to LLMs. Our use of them will require increasing transparency and skepticism as we continue to appreciate how LLM tools can earnestly shoulder substantial aspects of our work, reducing the distance between asking questions and enacting experiments. 

Students and researchers face a grave danger from overdependence on LLMs. Their abuse can unmoor an epistemic chain stretching back to the recognition of solstices, the invention of agriculture, and the use of fire. It occurs when students ask engines to answer mathematical operations rather than scaffolding understanding in their own minds, or when researchers task LLMs to create the very benchmarks that define a positive result. Current educational incentive structures (namely homework and grades), paired with LLM tools, are already leading to undesired learning outcomes \citep{stromberg_generative_2026}. The increasing threats of cognitive surrender \citep{chayka_ai_2025, shaw_thinking_2026} and skill atrophy \citep{thompson_coding_2026} among students and researchers will erode our and future scientists' capacity to ``[see] further ... by standing on the shoulders of Giants'' \citep{Newton1675Hooke}.

LLM abuse is, however, a symptom of the industrialized scientific framework that has distanced the praxis of research from its underlying questions \citep{link_time_2008, nasem_transforming_2025}. The pressure to rapidly publish research among even undergraduates \citep{krauss_earlycareer_2023, follette_landscape_2026}, the near-random access to research funding \citep{fang_research_2016, patat_peer_2018, pier_low_2018}, the pressure to present an industriousness aesthetic \citep{woolston_phds_2019, woolston_postdoc_2020, basu_phd_2026, gross_how_2026}, and the mental health concerns affecting junior researchers \citep{bergvall_impact_2025} are trends that will only be accelerated by the naïve use of tools like LLMs. They will obscure and distance us from our foremost task as scientists — deepening our relationship with the World, appreciating its mysteries, and communicating it with those who entrust us with the task. 

I argue that if we are to step away from the epistemic cliff over which we find ourselves leaning, fundamental aspects of the practice of our discipline must be re-framed to renew the underlying purpose of engaging with our profound instinct to ask questions \citep{marshack_cognitive_1972, ghezzi_chankillo_2007}. Therein, we must recognize that science has always existed within a broad spectrum of urgency -- today perhaps bounded by curing cancer and reconciling quantum mechanics and gravity -- while underpinned by the same principles and motivations. Urgency, however, does not solely define the utility of inquiry. Rather, humans have demonstrated across millennia that the pursuit of the ineffable is as essential as our biological needs, leveraging enormous resources to erect monuments in memory of the stars\footnote{cf. Chichén Itzá's \textit{Caracol} observatory \citep{aveni_caracol_1975}, Tawantinsuyu's (the Inka Civilization's) \textit{Inkaraqay (El Mirador)} observatory, Stonehenge more than 4,500 years ago \citep{darvill_keeping_2022}, the \textit{Nancy Grace Roman} Space Telescope, and many more.}. The instrumentality of our efforts must be understood in this context; the work of healing maladies and observing black holes are extensions of perennial human needs\footnote{Here defined within the philosophical tradition (see e.g. \citet{brock_needs_2024} for a review).}. As such, scientific labor -- that which seeks to grow the connection between humanity and the unknown -- must be understood as being done on behalf of and for people, vested with the responsibility of carrying that trust. 

Science is threatened because LLMs are optimized to appear as if they are performing all the tasks of a scientist, from data reduction to writing papers, and yet are estranged from the responsibilities they entail. The following principles are proposed to re-contextualize the purpose, and duties, of scientific inquiry in an era where human dignity has been prescribed by output and is therefore susceptible to the logics of mechanistic replacement \citep{leoxiv_magnifica_2026}. 

\begin{enumerate}[label=\Roman*.]
    \item \textbf{Science is one of many paths towards Truth}  %
    
    Paintbrushes, holy texts, and calculus are each a language with which humans have negotiated the nature of reality, all along a spectrum of infinite human questions and experiences. In situating science as an elementary and co-equal lens through which we engage our curiosity, the use of mechanistic tools to perform science in humans' stead is equivalent to stating they are capable of praying on our behalf. What, then, makes science and its peer modes of inquiry inherently different from the feats performable by LLMs or any other scientific tool?    

    \item \textbf{Science, like all knowledge systems, is relational} %

    All knowledge is a function of comparison with its like and unlike, or so described Heraclitus in framing our epistemic framework millennia ago \citep{graham_heraclitus_2023}. %
    Its corollary is that the human capacity to build relation is the key intermediary for all understanding, tracing connections between ideas and observations, just as much as between people. But, as Deloria \cite{deloria_god_2003, jr_metaphysics_2016} argues, all relations are themselves entanglements of ethical and ontological responsibilities. These considerations are what drive questions of scientific trust, and are what fundamentally motivate all efforts to grow our appreciation of the unknown. Webs of relationships are what stir us, and lead scientists to compose questions like how we came to exist as a mote of dust suspended on a sunbeam \citep{sagan_pale_2011}. How we weave a scientific ethic between those human and non-human relationships is a question we have too often ignored \citep{swanner_mountains_2013, helfrich_cultural_2014, casumbal-salazar_fictive_2017, hobart_home_2019, kahanamoku_native_2020}, but it is precisely these connections that compel our inquiry, and differentiate us from matrices.

    \item \textbf{Science's instrumentality depends on critique} %

    Science could be defined by the capacity to relate independent observations from peer relational beings (i.e. people) to arrive at a shared concept of reality. This process is only possible through open and continuous critique\footnote{Here understood in its Kantian sense (see \citet{kant_critique_1996,  grier_kants_2022}).}, which itself is only possible thanks to our capacity to experience and appreciate the shadow of the inaccessible, or rather, Truth. Thereafter, parameterizations of empirical analysis, such as falsifiability \citep{popper_logic_2002}, draw instrumental predictive capacities that may help ease suffering and further our curiosity -- uniquely human goals. The over-reliance on LLMs and expectations that they will soon perform experiments of their own design \citep{schwartz_claudeshaped_2026}, however, represent a choice to inhabit the metaphysical at the expense of experience, and they invite a surrender of doubt and intellectual humility. This moment demands a reexamination of our foundations and care for uplifting the capacity of critique. We must return to the underlying motivation for why we perform science: to relate theory and experience and fulfill human needs.

    \item \textbf{Machines cannot perform science in our place}

    While it may be possible that conscious moral agents made of silicon and logic gates may one day emerge from architectures like LLMs\footnote{Some believe this day to be nearer than expected \citep{dias_religious_2026}, and others that it necessarily cannot occur \citep{seth_three_2026}.}, until then they are unable to see the warp and weft of the cosmos. They are incapable of wonder, empathy, and regret, the relations to people and place that motivate all human inquiry. And yet, we may ascribe to them these capacities, abdicating increasing amounts of our skepticism and cognition in return for ease. Much like all other forms of art, the act of our doing the work is what defines the output. We must choose to create science, to reason through our problems, to build relationships with the mysteries of the cosmos and with each other.

    \item \textbf{The right of all to learn and wonder must be ensured} 

    At this time, the incentive structures in place in educational and professional spaces encourage maximization. This environment will reward LLM abuse, encouraging humans to offload tasks and decisions at the risk of never learning to perform the tasks LLMs now seem to be able to easily accomplish. Educational institutions are scrambling to adapt, and ought to consider radical interventions to reward deliberateness, patience, and thoughtful engagement with the material \citep{mitinitiativeonaiandeducation_report_, singer_us_2026}. Otherwise, we will see LLMs deliver an apotheosis of the banking model of education, wherein the process of learning is treated like the withdrawal and deposition of information, rather than an examination of the self and our relationship with the past and future \citep{freire_pedagogy_1993}. Science and all avenues of human understanding must become homes for peoples' interaction with the tangible and intangible. We have a responsibility to champion transparency and continuous exchange, responding to the curiosity of the public and being vocal about the individual right to learn and what may threaten it\footnote{In astronomy's context, this necessarily calls in the ways satellite and light pollution have divorced too many communities from our oldest stories and relations in the sky \citep{venkatesan_impact_2020, kyba_citizen_2023}.}.
    
    \item \textbf{Scientists have duties to and within the pursuit of knowledge}

    In all aspects of human endeavor, there is a fundamental dedication with the great mystery of existence \citep{tinker_stones_2004}, questions that science interacts with more regularly than most. Humans have an uncanny desire to probe these unknowns, raising temples and spacecraft in the process -- which demands responsibility from those entrusted with caretaking these relationships. The search for truth is a duty that cannot be distributed among computer nodes; rather it demands we earnestly ponder and relate to the present enigmas, and communicate our best efforts for others to take up the task. It falls to us to care for the ember of awe in each of us, and ensure its fanning for the next generation to hear stories by its warmth.

\end{enumerate}

The principles presented here are one attempt to clarify what makes Science a unique and yet fully intertwined means through which humans seek to understand themselves. In order for Science to survive an era where we may be less and less involved in the writing of analysis algorithms and every empirical step, it is imperative we fulfill the central tenet of the public’s trust\footnote{See also discussions on the ethical responsibilities of publicly-funded research, e.g. \citet{unesco_unesco_2021}.}. We owe it to ourselves to fully engage with and communicate the questions of reality, how they range from the atomic to the galactic, and deliver the crux of what we owe the public: a deeper relationship with the Universe from which we descend. Relationships to and between people, places, and ideas are the foundation of empiricism -- the nurturing of these lived connections and their underlying questions are indelible aspects of what it means to be a scientist. 

\medskip 

The efforts of humanity, from the \textit{Cueva de las Manos}\footnote{Cave of the Hands, Santa Cruz, Argentina, $\sim$7,300 BCE -- 700 CE \citep{gradin_investigaciones_1976, unesco_cueva_1999}} and Miró's \textit{Mains s'envolvant vers les constellations}\footnote{Hands Flying Off Toward the Constellations, 1974}, to our visits with our nearest celestial relative\footnote{See also \citet{harvey_stop_2024}.}, exist on a wide spectrum of human encounters with the ineffable, all while wondering what it means to emerge from quarks and leptons -- specks of existence so ghostly their observation invites disappearance. Science is, beautifully, no more and no less than art.

\section*{Acknowledgments}

Many thanks to D. Finkbeiner,  A.C. Thresher, M. Ashby, J.R. Martínez-Galarza, P. Cargile, S. Lucchini, D. Frostig, A.K. Cepeda Diaz, E.P. Benshirim, K.V. Tran, R. Wechsler, and L. Hernquist for thoughtful conversations over the past year that led to this work. Thanks to the Finkbeiner and Hernquist Groups and the Center for Astrophysics $|$ Harvard \& Smithsonian morning coffee group for their patience in hearing the ramblings that become some of the arguments contained here. My thanks to A.L. Córdova Phelps for the decades of philosophical paradoxes and conversations that informed this essay. This work is supported by award AST-2602636, partially funded by a generous gift of Charles Simonyi to the U.S. NSF Section of Astronomical Sciences. The award is made in recognition of significant contributions to Rubin Observatory’s Legacy Survey of Space and Time.

No LLM or machine-learning tools were used in the drafting or revision of the prose in this work. \texttt{Claude} Opus 5.5 \citep{anthropic_claudecode_2026} was used to interface with \texttt{Zotero} \citep{zotero_zotero_2026}, organize bibliographic information, and apply document formatting. 

\bibliographystyle{unsrtnat-etal}   %
\section*{References} %
\begin{multicols}{2}
\renewcommand{\bibsection}{}
\footnotesize
\setlength{\bibsep}{2pt}
\bibliography{references}
\end{multicols}

\end{document}